\documentclass[aps,prb,twocolumn,superscriptaddress,showpacs,floatfix]{revtex4-2}
\usepackage{amsmath}
\usepackage{amssymb}
\usepackage{amsfonts}
\usepackage{mathtools}
\usepackage{bm}
\usepackage{mathrsfs}
\usepackage{physics}
\usepackage{braket}
\usepackage{graphicx}
\usepackage{booktabs}
\usepackage{multirow}
\usepackage{adjustbox}
\usepackage{float}
\usepackage{placeins}
\usepackage{ragged2e}
\usepackage{times}
\usepackage[caption=false]{subfig}

\usepackage{xcolor}
\usepackage[normalem]{ulem}
\usepackage{indentfirst}
\usepackage[
    colorlinks=true,
    citecolor=blue,
    linkcolor=blue,
    urlcolor=blue
]{hyperref}

\newcommand{\Hhat}{\hat{H}}
\newcommand{\aop}{\hat{a}}
\newcommand{\nop}{\hat{n}}

\begin{document}
\title{Restoring boundary-induced effects in open-chain simulations of one-dimensional \\extended Bose-Hubbard model}
\author{Prasad Kumar Jena}\email{2023imsbph023@curaj.ac.in}
\affiliation{Department of Physics, Central University of Rajasthan, Ajmer - 305817, India}
\author{Hrushikesh Sable}\email{hsable@vt.edu}
\affiliation{Department of Physics, Virginia Tech, Blacksburg, Virginia 24061, USA}
\author{Kuldeep Suthar}\email{kuldeep.suthar@curaj.ac.in}
\affiliation{Department of Physics, Central University of Rajasthan, Ajmer - 305817, India}

\date{\today}

\begin{abstract}
We investigate the influence of boundary conditions on ground-state phase diagrams of the one-dimensional extended Bose–Hubbard model using the density-matrix renormalization group (DMRG) approach. Open boundary conditions (OBCs) modify the particle-addition and particle-removal energies because of the reduced nearest-neighbor coordination at the chain edges. Consequently, the phase boundaries are systematically shifted relative to those obtained with periodic boundary conditions (PBCs), leading to an underestimate of the incompressible regions. This boundary-induced effect is further reflected in the distinct spatial evolution of physical observables across quantum phase transitions. To mitigate these finite-size boundary effects, we introduce a density-modulated edge potential correction in which fixed auxiliary densities of an open chain extend the target insulating density pattern beyond the physical boundaries. The resulting boundary fields compensate for missing interaction contributions from neighboring sites. We demonstrate that, across the interaction regimes considered, the corrected OBC computations reproduce the PBC phase boundaries, particle-number sectors, and fixed-filling observables within numerical accuracy. Moreover, at a given maximum bond dimension, the corrected OBC computations retain convergence threshold comparable to those of conventional OBC computations while exhibiting substantially smaller truncation errors than their PBC counterparts. These results establish a computationally efficient DMRG approach with OBC to extract bulk properties of dipolar lattice systems in the presence of interaction-induced boundary effects.
\end{abstract}

\maketitle
\section{Introduction}
The realization of strongly correlated quantum phases with ultracold atoms in optical lattices has provided a versatile platform for exploring complex condensed-matter models under highly controlled conditions~\cite{jaksch1998,greiner2002}. The standard Bose-Hubbard model (BHM) that describes the competition between the kinetic energy associated with particle hopping and onsite repulsive interactions~\cite{fisher_1989}, has been extensively investigated using ultracold-atom systems. The tunability of lattice depth and interatomic interactions has enabled 
the experimental observation of superfluid (SF) to Mott-insulator (MI) transitions~\cite{greiner2002}. The dipolar atoms in optical lattices having finite magnetic dipole moments experience long-range dipole-dipole interactions. The extended Bose-Hubbard model (eBHM), which incorporates additional nearest-neighbour (NN) repulsive interaction in the BHM, provides a minimal description of these systems and has been realized in experiments~\cite{baier_16,su_23}. The additional interaction substantially enriches the ground-state phase diagram beyond the conventional SF and MI phases. In particular, sufficiently strong NN repulsion favours spatially modulated density distributions, leading to charge-density-wave (CDW) order, replacing uniform MI lobes with 
density-modulating insulating regions~\cite{kuhner2000,rossini2012,batrouni_2013}. Thus, the properties of the ground state are governed by the competition among hopping, onsite repulsion, NN interactions, and dimensionality of the system~\cite{Chanda_2025}. 

Beyond the SF, MI, and CDW phases, eBHM also supports a gapped Haldane-insulator (HI) phase~\cite{torre_06,berg_08,pollmann_10,rossini2012,batrouni2014,ejima_14,sugimoto_19} and a supersolid (SS) phase~\cite{scarola_2005,batrouni_06,mishra_09,batrouni_2013,batrouni2014,suthar_2020,kottmann_21}. The HI is distinguished from conventional insulating phases by a nonlocal string order in the absence of a long-range density-wave order. The SS phase is characterized by the coexistence of density-wave order and superfluid coherence. Previous investigations have primarily explored the SS phase in fixed particle fillings~\cite{kuhner_1998,kuhner2000,scarola_2005,mishra_09,deng_11,kawaki_17,kottmann_21}, although grand-canonical phase diagrams have also been
reported~\cite{batrouni_06,batrouni_2013,batrouni2014}. Despite these extensive studies, the extent to which boundary conditions influence the determination of phase boundaries and the stability regions of competing phases in the eBHM has not yet been systematically established.
  
Numerical investigations of one-dimensional (1D) interacting systems rely heavily on the density-matrix renormalization group (DMRG)~\cite{white1992,kuhner_1998,pai_03,schollwock2011} algorithm. Conventional finite-system DMRG is particularly efficient for open-boundary condition (OBC), for which the Hamiltonian admits a natural matrix-product state (MPS) representation. Although periodic boundary condition (PBC) can also be implemented within the MPS framework, the underlying periodic topology increases the entanglement and requires substantially larger bond dimensions to achieve precision comparable to that of open-chain calculations~\cite{verstraete2004,pippan2010}. Specialized periodic-MPS algorithms can mitigate some of these computational difficulties, but require modifications to the conventional open-chain DMRG framework. Consequently, OBC remains the preferred boundary choice for several larger-scale DMRG calculations. However, the computational advantages of OBC come at the expense of physical boundary effects~\cite{shibata2011}.

Previous studies have reported a sensitivity of the ground state of eBHM to open boundaries~\cite{kuhner2000,rossini2012,kurdestany2012,stumper2020}. In an open chain, translational invariance is explicitly broken at the boundaries, and each edge site has only one NN, in contrast to the bulk coordination number $z=2$. This reduction in coordination modifies the local interaction environment at the chain edges. Importantly, the resulting effect is not merely a conventional finite-size correction: the absence of a NN interaction bond changes the energy cost associated with adding or removing a particle at an edge relative to the corresponding bulk process. Consequently, the particle-addition and particle-removal thresholds obtained under bare OBC can differ systematically from those obtained with PBC, leading to shifts in the inferred phase boundaries and an underestimation of incompressible regions. An earlier approach to mitigating open-boundary effects in eBHM employed antisymmetric potentials applied at the two chain ends~\cite{stumper2020}. Although these potentials provide control over the edge occupation, they generally do not compensate for the missing NN interaction contribution. Therefore, such potentials do not systematically restore the particle-addition and particle-removal energies of the periodic system.  

In this work, we investigate the influence of boundary conditions on the ground-state phase diagrams of the 1D eBHM and introduce a density-modulated edge potential (DMEP) correction to mitigate the resulting boundary effects. The central idea is to supplement the open chain with fixed auxiliary densities that extend the target insulating pattern beyond its physical boundaries. The DMEP compensates for the static NN interaction contribution of the missing neighbouring sites, thereby restoring the local interaction environment at the chain ends. We demonstrate that the resulting $\mathrm{OBC}_{\mathrm{dmep}}$ calculations reproduce the phase boundaries of PBC, particle-number sectors, and fixed-filling observables across the interaction regimes considered. Importantly, the correction preserves the computational advantages of conventional open-chain DMRG. At a fixed maximum bond dimension, $\mathrm{OBC}_{\mathrm{dmep}}$ exhibits sweep counts and truncation errors comparable to bare OBC, whereas the corresponding PBC calculations require more sweeps and produce substantially larger truncation errors. Our results establish DMEP as an efficient boundary-correction scheme to recover bulk ground-state properties while retaining the favourable convergence properties of conventional OBC-DMRG.

The remainder of this paper is organized as follows. Sec.~\ref{sec:model_hamil} introduces the eBHM Hamiltonian, the three interaction domains, and the construction of DMEP. We then describe the numerical method and the order parameters used to characterize the quantum phases in Sec.~\ref{sec:numerics}. We discuss the effects of the boundary conditions on the ground-state phase diagrams and observables in Sec~\ref{sec:results}. Finally, Section~\ref{sec:conclusion} summarizes the findings and discusses broader applicability. 

\section{Model Hamiltonian}
\label{sec:model_hamil}
We consider a 1D eBHM, described by the Hamiltonian, 
\begin{equation}
  \Hhat = \!\sum^{L}_{i=1}\!-J\bigl(\aop_i^\dagger \aop_{i+1} + \mathrm{H.c.}\bigr) + \frac{U}{2}\nop_i(\nop_i-1) + V\!\,\nop_i\nop_{i+1} - \mu \,\nop_i,
  \label{eq:ham}
\end{equation}
where $\aop_i\, (\hat{a}_i^{\dagger})$ annihilates (creates) a boson on the $i$th site, $\nop_i = \aop_i^\dagger\aop_i$ is the local number operator, $J$ is the NN hopping amplitude, $U>0$ is the 
onsite interaction, $V>0$ is the NN interaction strength and $\mu$ is the chemical potential. Here, $L$ denotes the number of lattice sites. In the present work, we set $U=1$ as the unit of energy. 
 
The zero-temperature phase diagram of this model has been extensively studied~\cite{kuhner_1998,kuhner2000, rossini2012,Chanda_2025}. Although the model supports a rich variety of quantum phases, including the MI, CDW, HI, SS, and SF phases, the model exhibits a pronounced sensitivity to boundary effects arising from NN repulsion. In particular, the term $V\hat{n}_i\hat{n}_{i+1}$ leads to boundary-dependent contributions for the insulating regimes because the number of interacting neighbours differs between the bulk and boundary sites under OBC, while PBC preserve the uniform coordination number throughout the sites. Consequently, quantum phase boundaries extracted from finite chains with OBC may exhibit systematic shifts relative to those obtained with PBC, as illustrated below. 
 
\subsection{Edge bond effects and interaction domains}
\label{subsec:boundary_conditions} 
We first compare the local interaction environments under PBC and OBC. Under PBC, the chain forms a ring, with the sites $L$ and $1$ connected by an additional bond. Therefore, every site has the same coordination number $z=2$. In contrast, under OBC, the closing bond is absent, leaving the two edge sites, $i=1$ and $i=L$, with only one nearest neighbor each.

The reduction in edge coordination directly affects the energy cost of local density fluctuations. For instance, in the atomic limit, the energy required to add one boson to a site with initial occupation $n_i$ is given by $U n_i + V \sum_{j\in {\rm NN}(i)}n_j$. For a bulk site, the interaction contribution involves two NN occupations, whereas for an edge site in OBC, it involves only one. Thus, depending on the neighbouring occupations, particle addition at an edge can be energetically favourable than in the bulk. The corresponding particle-removal energy can be modified in a similar manner. Although the coordination mismatch is confined to the two boundary sites, the associated change in the particle-addition and -removal threshold is governed by the energy contribution of the missing bond, which is of order $V$, and therefore does not vanish in the thermodynamic limit.    
\begin{figure*}[ht]
\centering
\makebox[\textwidth][c]{%
    \subfloat[\label{fig:schematic_a}]{%
        \includegraphics[height=6.5cm,width=6.7cm]{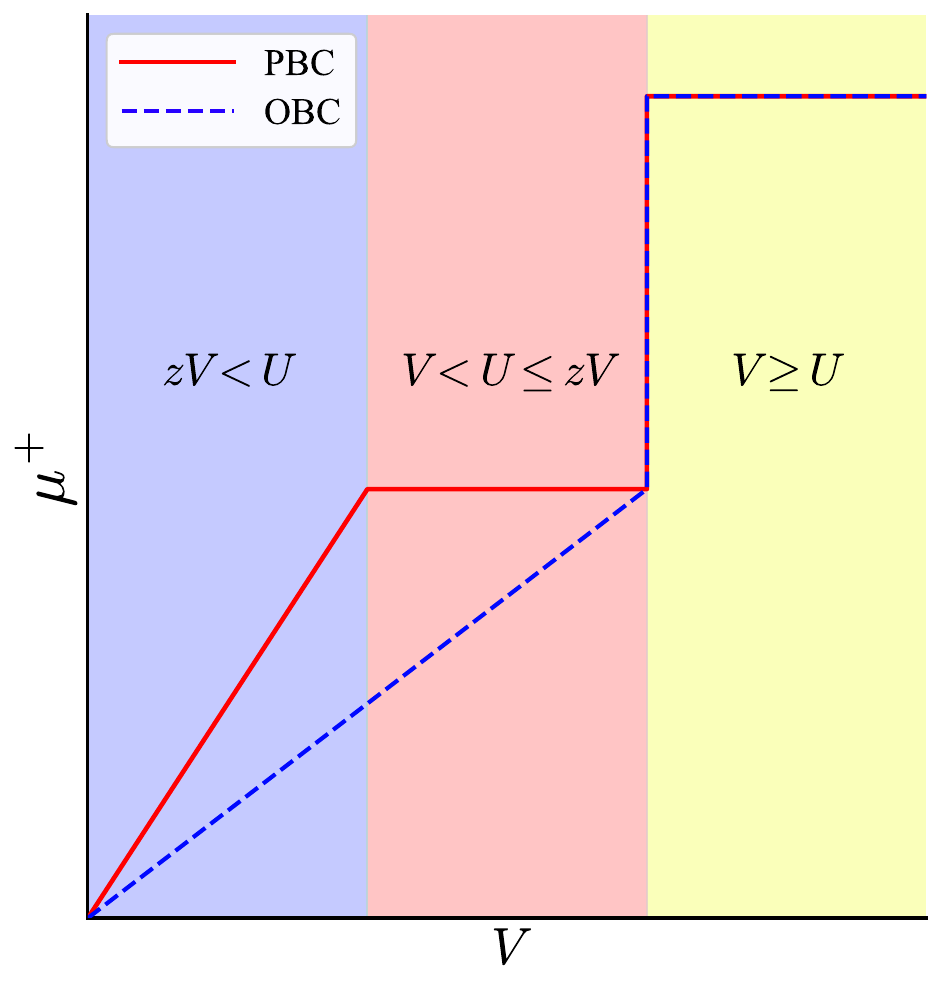}%
    }%
    \hspace{0.02\textwidth}%
    \subfloat[\label{fig:schematic_b}]{%
        \includegraphics[height=6.25cm,width=12cm]{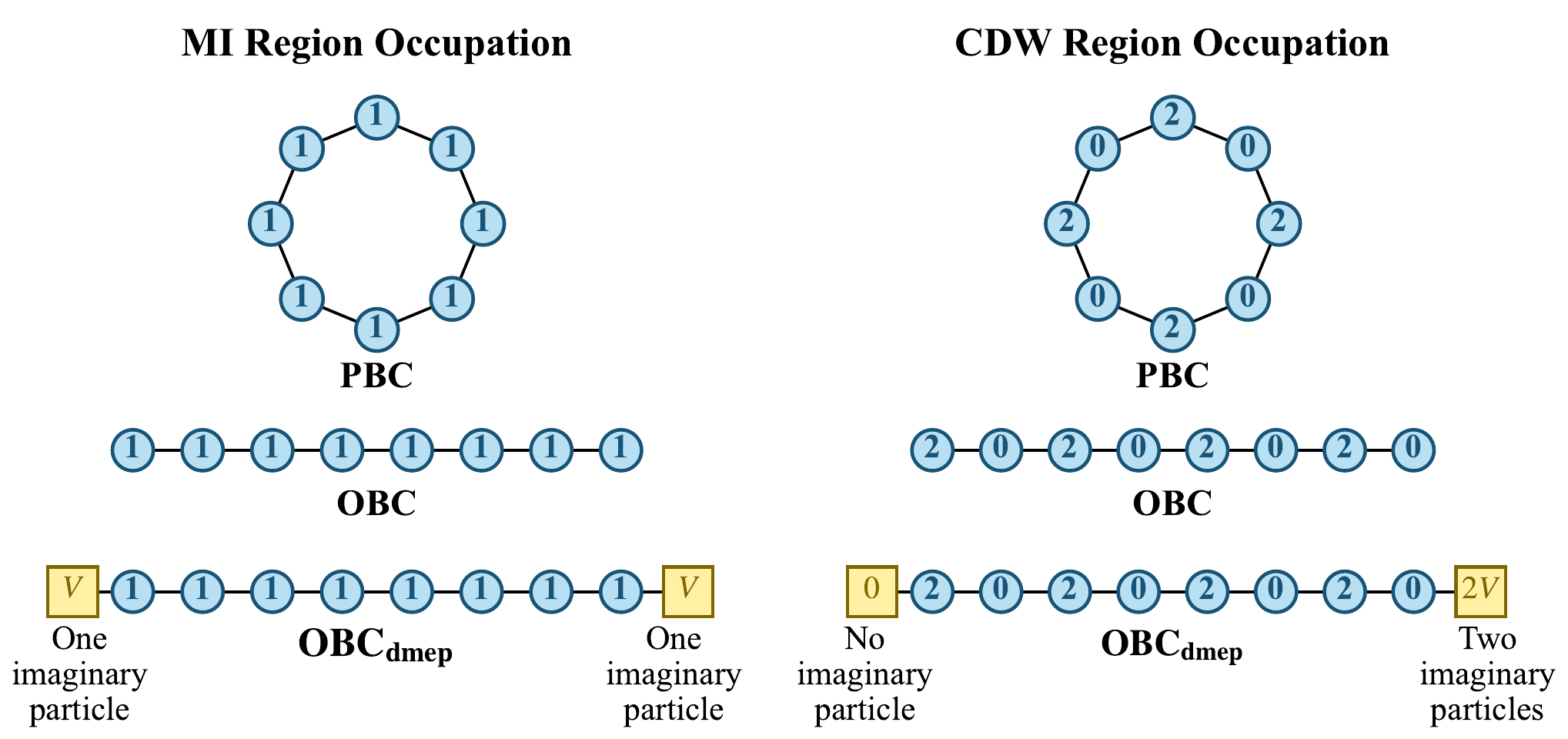}%
    }%
}
\caption{(a) Schematic behavior of the particle-addition boundary $\mu^{+}$ as a function of $V$ at $J=0$, illustrating the discrepancy between the PBC and OBC results. This discrepancy arises from the missing NN interaction bonds at the two open edges and motivates the definition of interaction domains in Eq.~\eqref{domains}. (b) Schematic representation of PBC, OBC, and density-modulated edge potential boundary conditions (OBC$_{\mathrm{dmep}}$) for representative MI and CDW backgrounds.}
\label{fig:schematics}
\end{figure*}
The extent of this boundary sensitivity is determined by the local excitation process that sets the lowest-energy threshold. This, in turn, depends on the competition between the onsite repulsion $U$ and NN interaction $V$, together with its enhanced coordination scale $zV$. Consequently, we distinguish three interaction domains, as illustrated in Fig.~\ref{fig:schematic_a}:
\begin{align}
  &\text{Domain~I:}   & zV &< U, \nonumber\\
  &\text{Domain~II:}  & V &< U \leqslant zV, \nonumber\\
  &\text{Domain~III:} & V &\geqslant U.
  \label{domains}
\end{align}
In Domain~I the onsite repulsion dominates over the coordination-enhanced NN interaction. This results in prominent MI phase lobes and CDW lobes remain relatively narrow. At sufficiently small hopping amplitudes, the insulating regions exhibit an alternating sequence of MI and CDW phases as filling is varied. In Domain~II, the onsite and NN interactions scales ($U$ and $zV$) become comparable, and the MI lobes are replaced by the CDW lobe~\cite{iskin2011}. In Domain~III, NN repulsion overwhelms onsite interaction, strongly favouring density-ordered configurations. These distinct interaction regimes provide a useful framework for organizing the boundary-induced corrections to the ground-state phase diagrams.

\subsection{DMEP boundary correction} 
\label{subsec:dmep} 
The preceding discussion identified the missing NN interaction bonds at the two ends of the chain as the primary source of boundary-induced shifts under OBC. To compensate for the resulting loss of interaction energy, we introduce a boundary prescription termed~\textit{density-modulated edge potential correction} (OBC$_{\mathrm{dmep}}$). The central idea is to restore, through appropriately chosen edge potentials, the interaction environment that an edge site would experience if the finite chain were embedded in the corresponding insulating background. 

To construct this correction, we introduce two fixed auxiliary occupations, denoted by $n_0^\ast$ and $n_{L+1}^\ast$, associated with fictitious sites immediately outside the physical chain. These auxiliary occupations are not independent dynamical degrees of freedom; rather, they encode the continuation of the target bulk density profile beyond the open boundaries. The resulting DMEP term is  
\begin{equation} 
  \hat{H}_{\mathrm{dmep}} = V n_0^\ast \hat{n}_1 + V n_{L+1}^\ast \hat{n}_L,
  \label{eq:dmep_general} 
\end{equation} 
and the modified open-chain Hamiltonian is 
\begin{equation}
  \hat{H}_{\mathrm{OBC}_{\mathrm{dmep}}} = \hat{H}_{\mathrm{OBC}} + \hat{H}_{\mathrm{dmep}}, 
  \label{eq:ham_obc_dmep} 
\end{equation} 
where $\hat{H}_{\mathrm{OBC}}$ denotes the Hamiltonian of eBHM [Eq.~\eqref{eq:ham}] under open boundary conditions. The two additional terms in Eq.~\eqref{eq:dmep_general} account for the static density-interaction contributions associated with the missing bonds $(0,1)$ and $(L,L+1)$, thereby compensating for the interaction energy cost of the boundaries.

For an MI state with integer density $\rho^\ast$, the target density profile is spatially uniform. Accordingly, the auxiliary occupations are chosen as $n_0^\ast=n_{L+1}^\ast=\rho^\ast$. Substituting these values into Eq.~\eqref{eq:dmep_general}, we obtain  
\begin{equation}   
  \hat{H}_{\mathrm{dmep}}^{\mathrm{MI}} = V\rho^\ast \left( \hat{n}_1+\hat{n}_L \right). \label{eq:dmep_mi} 
\end{equation} 
For the unit-filled MI lobe, corresponding to $\rho^\ast=1$, the correction reduces to a boundary potential of strength $V$ acting on each edge site. The representative embedding of the MI state is illustrated in Fig.~\ref{fig:schematic_b}. This additional potential compensates for the missing NN density interaction at both ends of the open chain. 

For a CDW state, the auxiliary occupations must instead reproduce the spatially modulated density profile beyond the open boundaries. As an example, the half-filled CDW$(1,0)$ state is characterized by the bulk pattern $\cdots,1,0,1,0,\cdots $. If an edge site belongs to the empty sublattice, the adjacent auxiliary site is assigned unit occupation; whereas an edge site belonging to the occupied
sublattice requires zero-occupation auxiliary site. The same continuation prescription is applied independently at the two ends. For a CDW$(2,0)$ state, the auxiliary occupations are chosen analogously from the set $\{0,2\}$, according to the sublattice to which the corresponding edge belongs (see Fig.~\ref{fig:schematic_b}). 

In general, the DMEP prescription can be interpreted as a boundary-embedding scheme in which the physical open chain is supplemented by fixed external densities that reproduce the density pattern of the target insulating phase. This construction retains the computational simplicity of OBC while substantially mitigating the artificial shifts in phase boundaries arising from reduced coordination of the edges. Thus, DMEP provides a controlled and phase-dependent boundary correction that accounts for the density structure of the insulating state under investigation. A limitation nevertheless arises in phases that exhibit appreciable superfluid coherence. Since DMEP retains open hopping boundaries, off-diagonal correlations remain sensitive to the underlying geometry and may therefore differ from their PBC counterparts. Despite this limitation, the ground-state phase boundaries studied here can be reliably identified through complementary observables, particularly the charge gap and density-order correlations, which exhibit close agreement between DMEP and PBC.   

\section{Numerical Technique and Observables}
\label{sec:numerics}
The ground-state properties of the 1D eBHM are investigated using the DMRG method under both PBC and OBC. All calculations are performed using the finite DMRG algorithm implemented in the TeNPy library~\cite{johannes2024}. The ground state is optimized through successive sweeps, during which local tensors are updated sequentially along the chain. The sweeps are repeated until the ground-state energy satisfies the prescribed convergence criterion, $\Delta E \leqslant 10^{-8}$. We consider a maximum of $20$ sweeps and use a bond dimension of up to $150$. 
The local bosonic Hilbert space is truncated to a maximum occupation of $n_{\max}=5$ bosons per site. The resulting ground states are characterized using the order parameters introduced below to identify the different quantum phases of the eBHM.     

\subsection{Order parameters}
\label{subsec:order_parameters}
We characterize the ground-state phases using a set of complementary observables that probe incompressibility, density ordering, one-body coherence, and nonlocal correlations.

\textit{\textbf{Charge gap}}: The charge gap is defined in terms of the particle-addition and particle-removal energies as
\begin{equation}
  \Delta_{\mathrm{c}} = E(N+1)+E(N-1)-2E(N) = \mu^+-\mu^-,
  \label{eq:charge_gap}
\end{equation}
where $\mu^{+} = E(N+1)-E(N)$ and $\mu^{-} = E(N)-E(N-1)$ are the particle-addition and particle-removal energies, respectively, and $E(N)$ denotes the ground-state energy of the system with $N$ bosons. A finite charge gap in the thermodynamic limit characterizes an incompressible insulating phase, whereas its vanishing signals the onset of a compressible phase. Since the charge gap alone can not distinguish between different insulating phases, we further characterize the ground states using the correlation functions. 

\textit{\textbf{Structure factor}}: The staggered density order associated with the CDW phase is characterized by the static structure factor, obtained from the Fourier transform of the density-density correlation function
\begin{equation}
   S(k) = \frac{1}{L^{2}} \sum_{i,j} e^{ik(i-j)} \langle \hat{n}_i \hat{n}_j\rangle.
  \label{eq:Sq}
\end{equation}
A finite value of $S(\pi)$ in the thermodynamic limit signals long-range CDW order with alternating particle occupations, while $S(\pi)\rightarrow 0$ indicates the absence of a staggered density order. When CDW order coexists with superfluid phase coherence, the resulting phase is identified as a supersolid phase.

\textit{\textbf{One-body correlations and momentum distribution}}: The off-diagonal superfluid (ODSF) correlation function $\langle \hat{a}_i^{\dagger}\hat{a}_{j}\rangle$, measures the phase coherence between lattice sites separated by a distance $|i-j|$. The one-body correlations decay exponentially in the insulating phases whereas algebraically in the one-dimensional SF and SS regimes. The corresponding momentum distribution is obtained from the Fourier transform of the one-body correlations as 
\begin{equation}
   M(k) = \frac{1}{L^{2}}\sum_{i,j}e^{ik(i-j)} \langle \hat{a}_i^{\dagger}\hat{a}_{j}\rangle .  
\label{eq:Mq}
\end{equation}
The algebraic decay of one-body correlations gives rise to an enhanced occupation at zero momentum $M(k=0)$, providing a useful signature of superfluid coherence. Therefore, the SF phase is characterized by a finite value of $M(0)$, whereas the SS phase exhibits a finite $M(0)$ together with a finite staggered density order.

\textit{\textbf{Parity order}}: 
At unit filling, density fluctuations relative to the average particle density are characterized by the nonlocal parity correlator
\begin{equation} 
  \mathcal{O}_{\mathrm{p}}(r) = \left\langle \prod_{k=i}^{i+r} e^{i\pi(\hat{n}_k-\bar n)} \right\rangle,
  \label{eq:Parity}
\end{equation}
where $\bar n$ denotes the average particle density. The parity correlator remains finite in conventional insulating phases, including the MI and CDW phases, but vanishes in the HI phase. Therefore, it provides a useful diagnostic for distinguishing the HI from conventional insulating states.  

\textit{\textbf{String order}}: 
The nonlocal order characteristic of the HI phase is probed by the string-order correlator, defined as 
\begin{equation}
  {\mathcal{O}_{\mathrm{s}}(r) = \left\langle (\hat{n}_i-\bar n)\exp\left[i\pi\sum_{k=i}^{i+r}(\hat{n}_k-\bar n)\right](\hat{n}_{i+r}-\bar n)\right\rangle}.
  \label{eq:String}
\end{equation}
This correlator captures the hidden antiferromagnetic ordering of density fluctuations that characterizes the Haldane insulator. In contrast to local order parameters, string order probes the nonlocal correlations and provides a signature of the underlying hidden order. However, a finite string-order correlator alone is insufficient to identify the HI phase, since it may also remain finite in density-ordered states. The HI phase is identified by the simultaneous presence of finite string order and vanishing parity and staggered density order, i.e., $\mathcal O_{\mathrm s} \neq 0$, 
$\mathcal O_{\mathrm p} = 0$, and $S(\pi) = 0$. 

\subsection{Characterization of quantum phases}
\begin{table}[ht]
\begin{ruledtabular}
\begin{tabular}{lccccc}
Phase & $\Delta_{\rm c}$ & $S(\pi)$ & $M(q=0)$ & $\mathcal{O}_{\rm p}$ & $\mathcal{O}_{\rm s}$ \\
\hline
MI  & $\checkmark$ & $\times$      & $\times$      & $\checkmark$ & $\times$      \\
CDW & $\checkmark$ & $\checkmark$  & $\times$      & $\checkmark$ & $\checkmark$  \\
HI  & $\checkmark$ & $\times$      & $\times$      & $\times$     & $\checkmark$  \\
SS  & $\times$ & $\checkmark$      & $\checkmark$      & $\checkmark$     & $\checkmark$  \\
SF  & $\times$     & $\times$      & $\checkmark$  & $\times$     & $\times$      \\
\end{tabular}
\end{ruledtabular}
\caption{{Characterization of the quantum phases of the 1D eBHM, based on the charge gap $\Delta_{\mathrm{c}}$ and other calculated order parameters. A check mark ($\checkmark$) denotes a finite quantity, whereas a cross ($\times$) indicates a vanishing quantity.}}
\label{tab:phase_characterization}
\end{table}
Table~\ref{tab:phase_characterization} summarizes the combined diagnostics employed to identify the different quantum phases of eBHM [Eq.~(\ref{eq:ham})]. The insulating phases are characterized by a finite charge gap and exponentially decaying one-body correlations. Among them, the MI phase exhibits a finite parity order, whereas the CDW phase is characterized by a finite staggered density order, as reflected in $S(\pi)$. The HI phase is distinguished by finite string order in the absence of both parity and CDW order. In contrast, the SF phase is compressible and exhibits algebraically decaying one-body correlations. The SS combines algebraic one-body coherence with staggered density order.

\section{Results and Discussions}
\label{sec:results}
\begin{figure*}[t]
    \centering
    \includegraphics[width=0.98\textwidth]{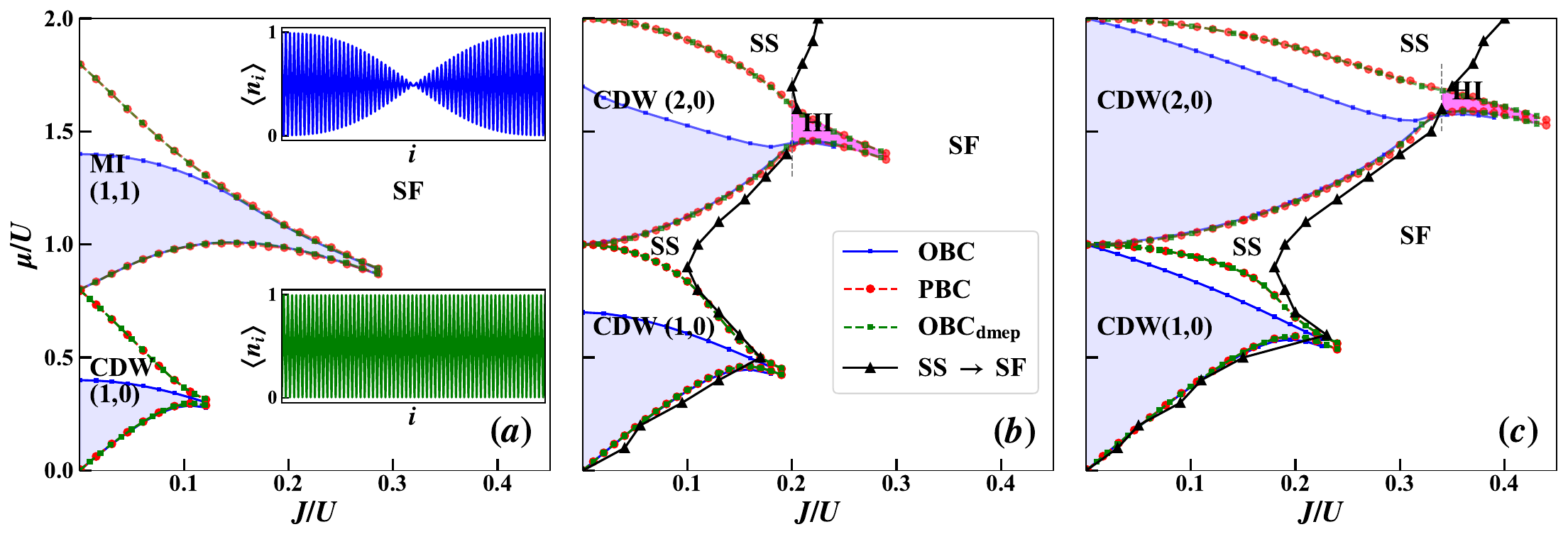}
    \caption{{
    Comparison of the grand canonical phase diagrams of Eq.~\eqref{eq:ham} obtained using PBC (red circles), OBC (blue shaded regions), and OBC with DMEP OBC$_{\mathrm{dmep}}$ (green circles) for a lattice of size $L=128$ in three interaction domains: (a) Domain~I ($2V<U$; $V=0.4$, $U=1$), (b) Domain~II ($U<2V$; $V=0.7$, $U=1$), and (c) Domain~III ($V=U=1$). The first and the second insulating lobes correspond to average densities $\rho=0.5$ and $\rho=1$, respectively. The inset in (a) shows the density profiles obtained using OBC (top) and DMEP (bottom) at $J/U = 0.02$ and $\mu/U=0.3$. The Haldane insulator region is shaded pink in (b) and (c). The SS-SF phase boundary, obtained using OBC$_{\mathrm{dmep}}$, is presented by lines with black triangles.
    } }
    \label{fig:Phases_all_domain}
\end{figure*}

\subsection{Ground state phase diagrams}
\label{sec:ground_phd}
Fig.~\ref{fig:Phases_all_domain} shows the comparison of the ground-state phase diagrams obtained using PBC, bare OBC, and OBC with DMEP across different interaction regimes. A notable feature of the bare-OBC results is the pronounced shift of the phase boundaries of the insulating phases along the $\mu$-axis. The shift originates from the reduced NN coordination at the two edges of the open chain and remains appreciable even for large system sizes. However, the critical hopping strength remains nearly unchanged under all three boundary conditions. These observations indicate that the boundary effects are predominantly manifested in the strong-interaction regime, particularly at small hopping strengths. 

In Domain~I, where $zV<U$ [Fig.~\ref{fig:Phases_all_domain}(a)], the $\rho=1/2$ CDW lobe extends over the chemical potential interval $\mu\in[0,\,2V]$ in the atomic limit $(J = 0)$ under PBC~\cite{pai_05}, assuming an even number of lattice sites. In contrast, under bare OBC, this interval is reduced to $\mu\in[0,\,V]$, which corresponds to a shift in the upper phase boundary by $V$. This difference arises primarily from the particle-addition energy $\mu^{+}$, whereas the particle-removal energy $\mu^{-}$ remains identical for both boundary conditions. It should be noted that the half-filled CDW state remains stable against hole excitation for $\mu>0$ under both PBC and OBC. However, open boundaries reduce the NN interaction energy cost associated with the particle addition, since empty edge sites have only one NN. The boundary-induced asymmetry is also reflected in the atomic lattice distribution: under OBC, the density pattern changes near the center of the chain, giving rise to formation of a domain wall and a spatially varying density envelope [blue curve in the inset of Fig.~\ref{fig:Phases_all_domain}(a)]. Furthermore, the edge excitation remains energetically favourable even as the size of the system increases. A similar boundary-dependent behaviour is also observed for the unit-filled MI lobe, whose upper boundary shifts from $U+2V$ under PBC to $U+V$ with OBC. Since the critical hopping strength of CDW (MI) - SF phase transition remains essentially unchanged across the two boundary conditions, the shift in the upper phase boundary along the $\mu$-axis is primarily attributed to the reduced NN interaction at the edges of the open chain.

In the strong NN interaction regime, where $zV>U$ (Domain II), NN repulsion favours configurations in which particles are redistributed in different sublattices to minimize the interaction energy. 
Consequently, the uniform insulating phases are replaced by density-modulating insulating phases. Here, at a representative value $V=0.7$, the MI(1,1) lobe is replaced by the CDW(2,0) phase lobe. 
As in Domain I, the particle-addition $\mu^{+}$ phase boundary exhibits a pronounced discrepancy between PBC and OBC [Fig.~\ref{fig:Phases_all_domain}(b). This difference originates from the reduced energy cost of adding a boson at an edge site under OBC.
\begin{figure}[!ht]
    \centering
    \includegraphics[width=\columnwidth]{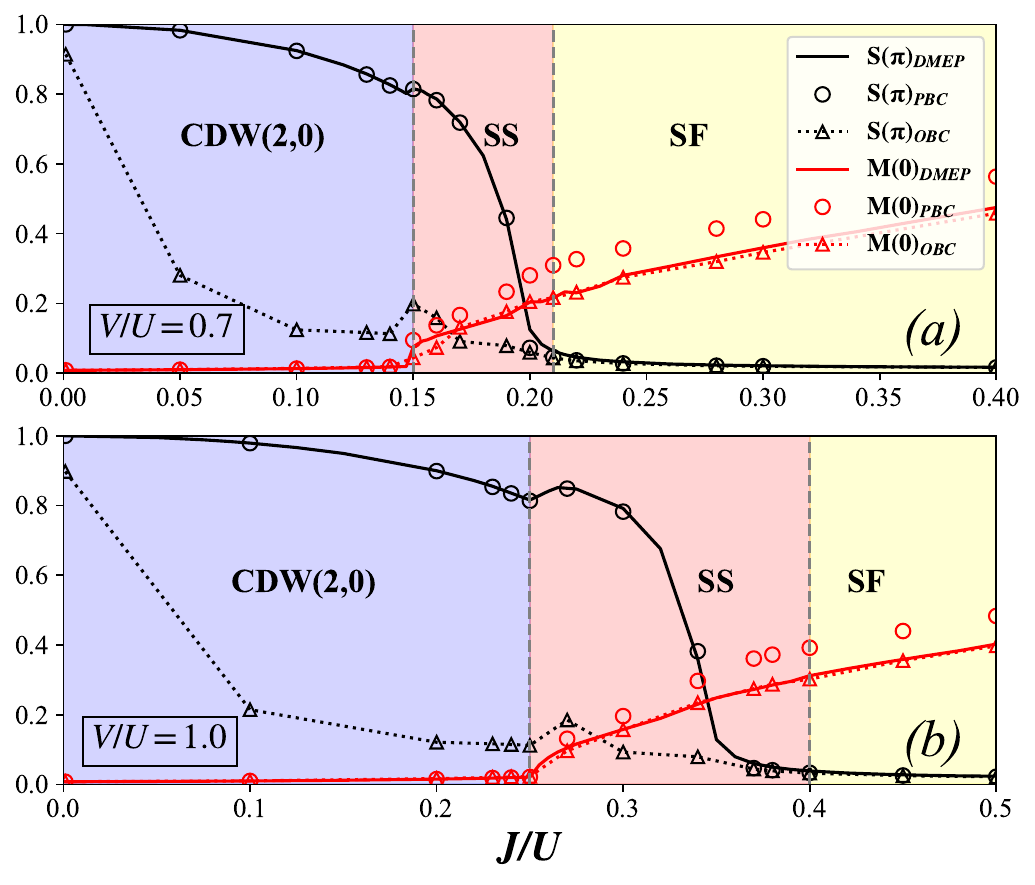}
    \caption{{ 
    Variation of the static structure factor $S(\pi)$ (black) and zero-momentum one-body correlation $M(0)$ (red) as functions of hopping strength $J/U$ at fixed $\mu/U=1.8$. The evolutions of the 
    order parameters are shown for OBC$_{\mathrm{dmep}}$ (solid lines), PBC (open circles) and the OBC (dashed lines). The upper and lower panels correspond to $V/U=0.7$ and $V/U=1.0$, respectively. }} 
    \label{fig:SS_fixed_mu}
\end{figure}

The boundary dependence of $\mu^{+}$ can be understood from simple energetic considerations in the atomic limit. For the CDW(1,0) phase in Domain I, the lowest-energy particle-addition process under OBC involves adding a boson to an empty edge site. Since this site has only one nearest neighbor occupied, the corresponding energy cost is $\mu_{\rm OBC}^{+} = V$. Under PBC, by contrast, every empty site has two occupied NNs, resulting in $\mu^{+}_{\rm PBC} = 2V$. This difference accounts for the distinct upper phase boundaries of the CDW lobe under the two boundary conditions. In Domain~II, the particle-addition process for the CDW(1,0) phase is qualitatively different. Under PBC, the strong NN repulsion makes it energetically favorable to add bosons to an already occupied site, yielding $\mu^{+}_{\rm PBC} = U$. Under OBC, however, adding a boson to an empty edge site remains energetically favourable, giving $\mu^{+}_{\rm OBC} = V$. A similar boundary-dependent behaviour is shown by the CDW(2,0), whose phase boundaries also differ between PBC and OBC. Further details of the atomic limit comparisons are provided in Appendix~\ref{app:appendB}. Note that the region near the tip of the CDW(2,0) phase lobe is characterized by the HI phase, indicated by the pink-shaded region. The influence of boundary conditions on the HI phase is discussed in Section~\ref{subsec:HI} for a fixed particle filling.

Domain~III [Fig.~\ref{fig:Phases_all_domain}(c)] exhibits a qualitatively different behavior. In the atomic limit $(J\rightarrow0)$, the insulating phase boundaries obtained under OBC and PBC nearly coincide, indicating that the reduced NN interaction at the edge sites no longer plays a dominant role in determining the particle-addition energy. However, at finite hopping strengths, a discrepancy between the OBC and PBC phase boundaries develops and becomes increasingly pronounced as the lobe tip is approached. This discrepancy eventually vanishes at the critical point, where the insulating gap closes. Thus, in contrast to the nearly constant boundary shifts, observed in Domains~I and II in the atomic limit, the boundary-dependent corrections in Domain~III emerge at finite hopping and reflect the interplay between kinetic delocalization and boundary interaction environment.  
\begin{figure*}[!ht]
  \centering
  \makebox[\textwidth][c]{%
  \includegraphics[width=0.98\textwidth]{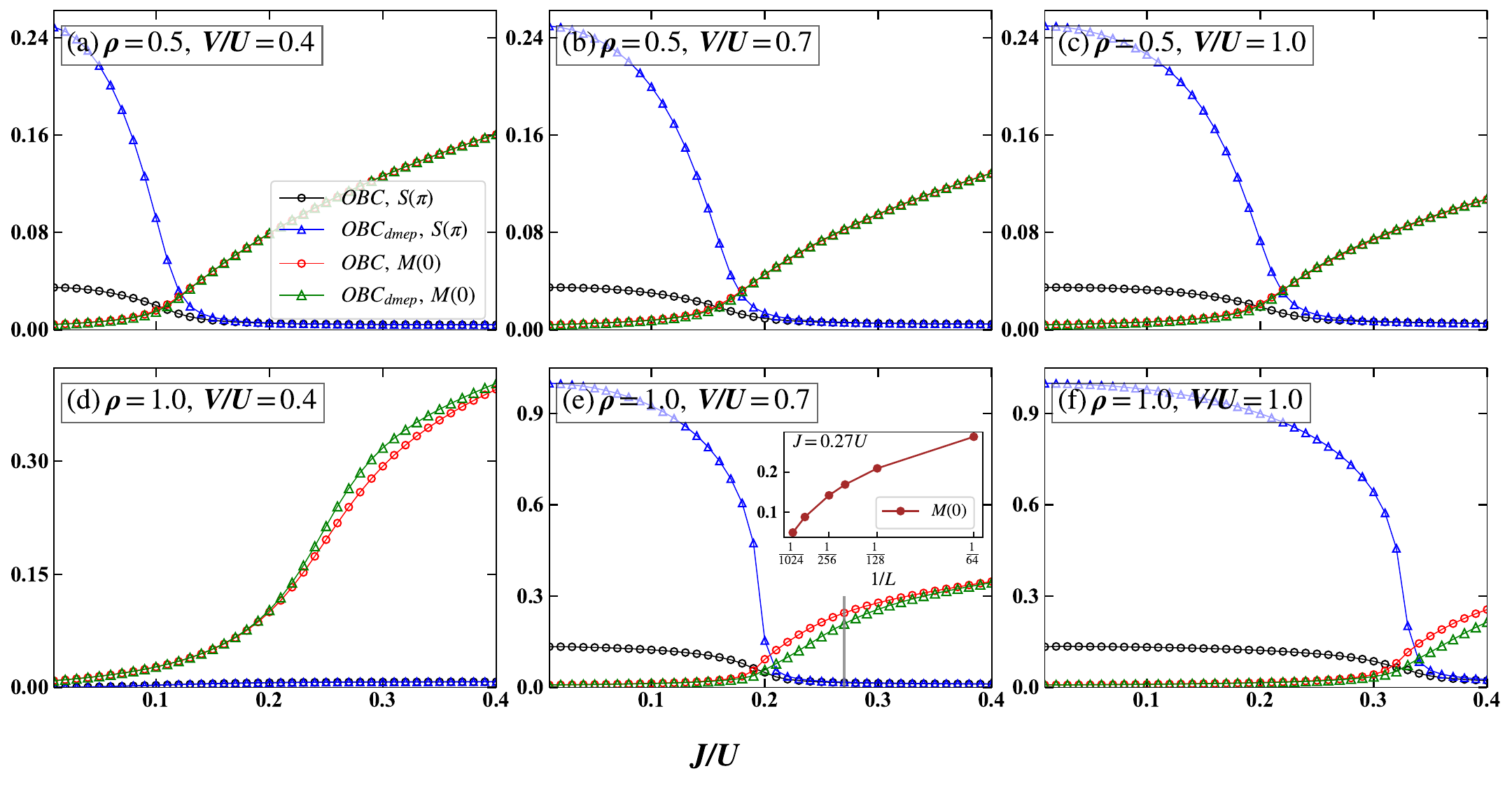}}
  \caption{{Static structure factor $S(\pi)$ and zero-momentum one-body correlation $M(0)$ as functions of $J/U$ in the three interaction domains. Panels (a)-(c) show results at half-filling, ($\rho=1/2$), while panels (d)-(f) correspond to unit-filling ($\rho=1$). Blue and green curves represent results obtained using bare OBC and $\mathrm{OBC}_{\mathrm{dmep}}$, respectively. The inset in (e) shows the finite-size scaling of $M(0)$ at $J/U=0.27$. The Haldane-insulating regime in Domains~II and III at unit-filling is identified separately using the nonlocal string order and is discussed in Sec.~\ref{subsec:HI}.}}
  \label{fig:phase_identification}
\end{figure*}

The DMEP correction eliminates these boundary-induced deviations in \emph{all} interaction domains. By incorporating the static interaction field associated with the missing exterior NN densities, DMEP restores the particle-addition and particle-removal energies at the boundaries to their corresponding bulk values. Consequently, the corrected chemical-potential thresholds closely reproduce the insulating phase boundaries that are obtained under PBC without appreciably modifying the critical tunneling strengths. Further details on the critical tunneling strengths determined by the vanishing of $\Delta_c$ are provided in Appendix ~\ref{app:appendC}. Unlike bare OBC, the density profile exhibits no sign reversal or domain wall formation, but instead retains the bulk density pattern, as illustrated by the green curve in the inset of Fig.~\ref{fig:Phases_all_domain}(a). Within the numerical resolution and system sizes considered here, the insulating phase boundaries computed with DMEP are indistinguishable from their PBC counterparts throughout the phase diagrams. These results demonstrate that DMEP effectively eliminates the dominant missing-coordination artifact while retaining the computational advantages of OBC. We further note that the opposite edge potentials introduced in Ref.~\cite{stumper2020} suppress domain-wall configurations but do not account for the missing NN interaction contributions at the boundaries, unlike the DMEP.

We now turn to the phase boundaries associated with the SS-SF phase transition. Figure~\ref{fig:SS_fixed_mu} shows the evolution of the structure factor $S(\pi)$ and the SF order parameter $M(0)$ as a function of $J/U$ for the three boundary conditions considered. At small $J/U$, $S(\pi)$ remains finite, while $M(0)$ vanishes, characterizing the incompressible CDW phase. With increasing hopping strength, both order parameters become finite over an intermediate parameter regime, signaling the emergence of the supersolid phase. At sufficiently large $J/U$, $S(\pi)$ vanishes while $M(0)$ remains finite, indicating a transition to the compressible and spatially uniform SF phase. Following this identification, we determine the critical points of the SS-SF phase transition for different values of 
$\mu/U$ by locating the critical $J/U$ at which $S(\pi)$ vanishes while $M(0)$ remains finite. These transition points lie outside the insulating (CDW) phase lobes, where the charge gap $\Delta_c$ vanishes, thereby confirming the compressible nature of the SS phase.

A notable feature of Fig.~\ref{fig:SS_fixed_mu} is the close agreement between the results of PBC and $\mathrm{OBC}_{\mathrm{dmep}}$ for the structure factor $S(\pi)$. In contrast, bare OBC significantly modifies the magnitude and evolution of $S(\pi)$, particularly in the density-ordered regime. This discrepancy is attributed to the boundary-induced distortion of the alternating density pattern, which develops a spatially varying envelope under bare OBC. The DMEP auxiliary fields compensate for the missing NN interaction environment, thereby restoring the density correlations obtained under PBC. In regimes with appreciable superfluid coherence, the $\mathrm{OBC}_{\mathrm{dmep}}$ results remain close to those obtained with bare OBC, while quantitatively differ from PBC values. This difference stems from the fact that DMEP restores only the static interaction field associated with the missing NN bonds, whereas the hopping connection between the two ends of the chain remains absent. Consequently, the off-diagonal correlations are sensitive to the open-chain geometry and are not fully recovered by the DMEP correction. Importantly, this discrepancy has negligible effect on the critical tunneling strength of the CDW-SS transition. Thus, these results indicate that DMEP effectively restores the bulk density-ordering behavior and the corresponding phase boundaries, while retaining the limitations of OBC in capturing off-diagonal correlations.

Finally, we note that the origin of the anomalous insulating phase boundaries obtained under OBC can also be understood from the particle-number distribution of the ground state. As shown in Appendix~\ref{app:number_scan}, the insulating region obtained with bare-OBC encompasses two particle-number sectors, $N=L/2$ and $N=L/2+1$, whereas both PBC and $\mathrm{OBC}_{\mathrm{dmep}}$ retain only the commensurate sector $N=L/2$. The additional particle-number sector under bare-OBC arises from reduced particle-addition energy at an empty edge site and therefore corresponds to a boundary-induced $N$ rather than a distinct bulk insulating phase.

\subsection{Observables at fixed-filling with DMEP correction}
\label{sec:observables}
The preceding analysis showed that the DMEP correction restores the chemical-potential boundaries of the insulating lobes to their corresponding PBC values. We now investigate whether this agreement also extends to observables evaluated at different fixed filling sectors. Figure~\ref{fig:phase_identification} compares the static structure factor $S(\pi)$ and the zero-momentum off-diagonal superfluid correlation $M(0)$ obtained under bare OBC and $\mathrm{OBC}_{\mathrm{dmep}}$. These quantities probe, respectively, staggered density correlations and off-diagonal long-range order. 

At half filling [Figs.~\ref{fig:phase_identification}(a)-(c)], $S(\pi)$ remains finite at small values of $J/U$, characterizing the CDW insulating phase. As the hopping strength increases, $S(\pi)$ gradually decreases and eventually vanishes, while $M(0)$ increases, signaling the development of superfluid correlations and the onset of phase coherence. The dependence on the choice of boundary conditions is evident within the insulating regime. As shown in Fig.~\ref{fig:SS_fixed_mu}, bare OBCs modify both the magnitude and hopping dependence of $S(\pi)$ relative to PBC, particularly in the vicinity of the transition. The discrepancy originates from the breaking of translational symmetry at the chain boundaries, which induces an edge-density reconstruction that propagates into the finite-chain density correlations and consequently alters the spatially averaged structure factor. Thus, although the OBC correctly identifies the insulating phase, these yield noticeably different values of the corresponding finite-size order parameter. 

The DMEP correction restores the density modulation to a configuration consistent with the continuation of the target bulk density pattern, thereby the resulting $S(\pi)$ curves agree with their PBC counterparts. In particular, for the CDW(1,0) phase, $S(\pi) = 0.25$ in the atomic limit with $J=0$. This value follows from the fact that, for one of the two degenerate staggered density-wave orders in the even site chain, the staggered density contribution satisfies $\sum_{i} (-1)^{i} n_{i} = L/2$. On the other hand, the absence of a density ordering under bare OBC leads to a reduced value of $S(\pi)$. Therefore, the agreement between PBC and $\mathrm{OBC}_{\mathrm{dmep}}$ extends beyond the chemical-potential phase boundaries to the density correlations of fixed particle-filling. The same qualitative behaviour is also followed for other values of $V$, corresponding to Domain-II and Domain-III, as shown in Fig.~\ref{fig:phase_identification}(b) and Fig.~\ref{fig:phase_identification}(c), respectively.

At unit filling, the second lobe in Domain~I corresponds to the MI phase [Fig.~\ref{fig:phase_identification}(d)]. Within this regime, $S(\pi)$ vanishes, whereas $M(0)$ increases as the system approaches the transition to the SF phase. The finite-size scaling of the charge gap yields the critical hopping strength $(J/U)_{c}=0.29$, which determines the tip of the MI lobe in Fig.~\ref{fig:Phases_all_domain}(a). We note that, in the insulating regime, the values of $M(0)$ are consistent with those obtained under PBC, but begin to deviate as the SF coherence sets in, as discussed previously. 

In Domains~II and III [Fig.~\ref{fig:phase_identification}(e) and Fig.~\ref{fig:phase_identification}(f))], an intermediate HI phase emerges between the CDW and SF phases, giving rise to a CDW-HI-SF quantum phase transition as the hopping amplitude increases. The HI phase and its characteristic nonlocal string-order signature under different boundary conditions are discussed in detail in Section~\ref{subsec:HI}. As observed for the other insulating phases, bare OBCs introduce noticeable finite-size deviations from the corresponding PBC results, whereas $\mathrm{OBC}_{\mathrm{dmep}}$ largely restores the bulk behavior. To locate the HI-SF transition, we performed a finite-size scaling of the zero-momentum SF correlation, $M(0)$, at $J/U = 0.27$. As shown in the inset of
Fig.~\ref{fig:phase_identification}(e), the zero-momentum correlation progressively converges to smaller values as the system size increases. The critical hopping strength of this transition is consistent with the values reported in previous studies~\cite{batrouni_2013,batrouni2014}. This further indicates that DMEP suppresses the leading boundary-induced distortions within the HI regime.

Together with the phase-boundary comparison in Fig.~\ref{fig:Phases_all_domain}, these results demonstrate that DMEP captures both the chemical-potential phase boundaries of the insulating lobes and the fixed-filling observables. Thus, the agreement between PBC and $\mathrm{OBC}_{\mathrm{dmep}}$ extends beyond the phase-boundary locations to the correlation functions that characterize the corresponding bulk insulating phases.

\subsection{Boundary correction of the Haldane-insulating regime}
\label{subsec:HI}
\begin{figure*}[!ht]
  \centering
  \captionsetup[subfigure]{labelformat=empty}
  \makebox[\textwidth][c]{%
  \subfloat[]{%
    \includegraphics[width=0.5\textwidth]{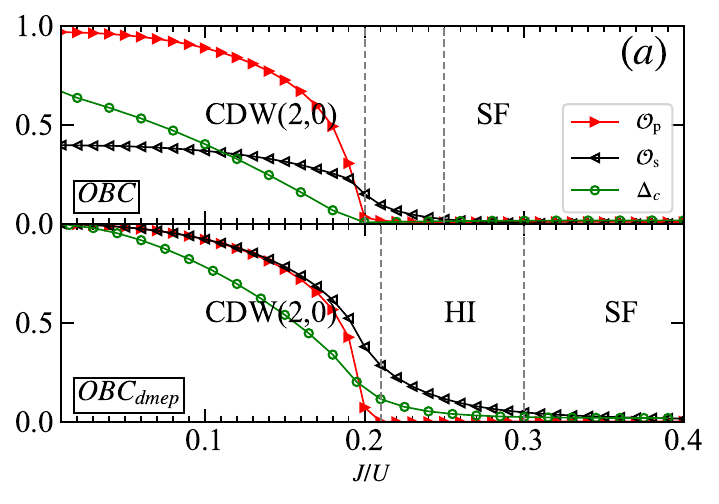}%
  }\hfill
  \subfloat[]{%
    \includegraphics[width=0.5\textwidth]{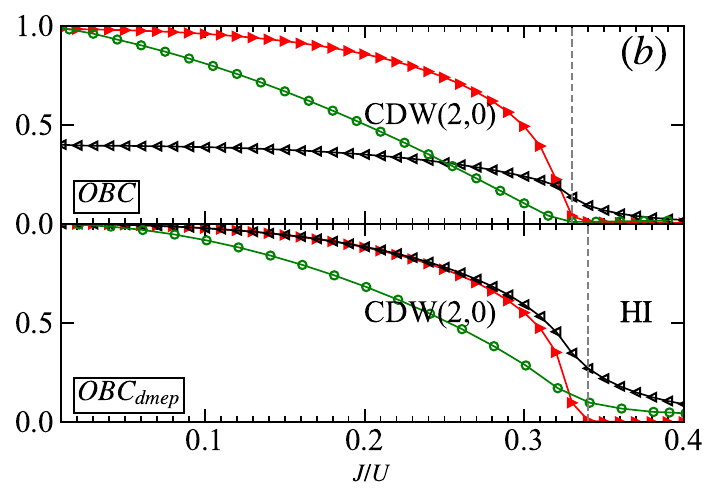}%
  }
}	
  \caption{{Evolution of the order parameters \(\mathcal{O}_s\) and \(\mathcal{O}_p\), and the charge gap \(\Delta_c\) as functions of $J/U$ at unit filling \(\rho=1\), obtained using bare OBC and $\mathrm{OBC}_{\mathrm{dmep}}$. (a) Results for \(V=0.7\) \((U<2V)\), showing the characteristic HI region with increasing \(J/U\). (b) Results for \(V=1.0\) \((V=U)\), highlighting the CDW--HI transition and the effect of the DMEP correction on the phase boundaries. The DMEP results provide a consistent identification of the HI region by suppressing boundary-induced effects inherent to bare OBC, which otherwise lead to a vanishing charge gap over a parameter regime where the HI phase is expected.}}
  \label{fig:haldane_identification}
\end{figure*}

The preceding results showed that DMEP corrects both the chemical-potential boundaries of the insulating lobes and the fixed-filling observables. We now examine whether the same boundary correction also recovers the HI regime at unit filling. Figure~\ref{fig:haldane_identification} compares the results obtained with the bare OBC and $\mathrm{OBC}_{\mathrm{dmep}}$ for $V=0.7$ [Fig~\ref{fig:haldane_identification}(a)] and $V=1.0$ [Fig~\ref{fig:haldane_identification}(b)].
The PBC results agree with the $\mathrm{OBC}_{\mathrm{dmep}}$ curves within numerical resolution and are therefore not shown separately. Here we consider the string and the parity order parameters at a separation of $L/2$~\cite{batrouni_2013}. With DMEP, the decrease of $\mathcal{O}_{\rm p}$ and the onset of finite $\mathcal{O}_{\rm s}$ occur at the same hopping strengths as in PBC. Moreover, the resulting string-ordered interval also satisfies $S(\pi)=0$ and $\Delta_{\rm c}>0$, consistently recovering the HI region of the PBC. For $V=0.7$, the CDW-HI transition occurs at $J/U\simeq0.21$, in agreement with previous work~\cite{batrouni2014}.

Bare OBC, by contrast, yields a substantially narrower interval with finite string order. More importantly, the string-order signal within this boundary-dependent interval is not accompanied by the charge-gap behavior observed under PBC. In particular, $\Delta_{\rm c}$ is strongly suppressed and approaches zero within numerical resolution. Thus, a finite $\mathcal{O}_{\rm s}$ under bare OBC is not, by itself, sufficient to identify the same gapped HI region found under PBC. This discrepancy reflects the sensitivity of the particle-addition and particle-removal energies in an open chain to the reduced NN coordination and the resulting edge configurations.

The DMEP correction removes this inconsistency, thereby recovering the PBC charge gap together with the parity and string-order profiles. Thus, DMEP restores not only the extent of the string-ordered region but also the consistent set of bulk diagnostics needed to establish its identification as a gapped HI phase.

\subsection{Computational performance}
\label{sec:comp_adv}
The computational advantage of retaining an open-chain MPS structure is illustrated in Table~\ref{tab:dmrg_performance}, which compares the truncation errors obtained for different boundary conditions. 
\begin{table}[!t]
    \centering
    \caption{ 
    Number of DMRG sweeps required for convergence and corresponding final truncation errors obtained using PBC, bare OBC, and $\mathrm{OBC}_{\mathrm{dmep}}$. Results are presented for a unit-filled
    chain with $L=N=128$, interaction parameters $U=1$ and $V=0.4$. All calculations use the same convergence criterion and sweep protocol, with a maximum bond dimension of $\chi_{\max}=150$.}
    \label{tab:dmrg_performance}
    \resizebox{\columnwidth}{!}{ 
    \setlength{\arrayrulewidth}{1pt}
    \begin{tabular}{|c | cc | cc | cc|}
        \hline
        & \multicolumn{2}{c|}{PBC}
        & \multicolumn{2}{c|}{OBC}
        & \multicolumn{2}{c|}{$\mathrm{OBC}_{\mathrm{dmep}}$} \\
        \cline{2-7}
        \raisebox{6pt}{$J/U$}
        & Sweeps & Truncation error
        & Sweeps & Truncation error
        & Sweeps & Truncation error \\
        \hline
        0.05 & 4 & $3.29\times10^{-12}$ 
             & 4  & $1.09\times10^{-19}$
             & 4  & $1.09\times10^{-19}$ \\ \hline
        0.20 & 19 & $1.17\times10^{-6}$
             & 5  & $1.70\times10^{-11}$
             & 5  & $1.70\times10^{-11}$ \\ \hline
        0.50 & 21 & $9.96\times10^{-6}$
             & 8  & $6.02\times10^{-9}$
             & 8  & $6.22\times10^{-9}$ \\
        \hline
    \end{tabular}}
\end{table}
In TeNPy, the truncation error in a given MPS bond is defined as the discarded Schmidt weight, $\epsilon_{\rm tr}=\sum_{a>\chi_c}\lambda_a^2$~\cite{johannes2024}, where $\lambda_a$ are the Schmidt values with $a$ being the index that labels the coefficients in Schmidt decomposition, and $\chi_c$ is the number of Schmidt values retained after truncation. Table~\ref{tab:dmrg_performance} reports the maximum value of $\epsilon_{\rm tr}$ encountered during the final DMRG sweep. For a fixed maximum bond dimension $\chi_{\max}=150$, bare OBC and $\mathrm{OBC}_{\mathrm{dmep}}$ exhibit nearly identical convergence behavior. At $J/U=0.2$, both calculations converge within five sweeps, with a maximum truncation error of approximately $1.7\times10^{-11}$, whereas the PBC calculation requires $19$ sweeps and yields a truncation error of $1.17\times10^{-6}$. A similar trend is observed at $J/U=0.5$: PBC requires $21$ sweeps, compared to eight sweeps for both OBC and $\mathrm{OBC}{\mathrm{dmep}}$, while its maximum truncation error is approximately three orders of magnitude higher. These results show that the DMEP edge terms introduce no appreciable additional convergence cost relative to bare OBC for the cases considered, while retaining the substantially lower truncation errors associated with an open-chain MPS representation compared with the corresponding PBC calculations at the same maximum bond dimension.

\section{Conclusions}
\label{sec:conclusion}
We have presented a systematic DMRG study of boundary-condition effects on the ground-state phase diagram of the one-dimensional extended Bose-Hubbard model. By comparing PBC, bare OBC and $\mathrm{OBC}_{\mathrm{dmep}}$, we show that missing NN interaction bonds at the edges of an open chain induce substantial shifts in the phase boundaries of insulating phases along the chemical-potential axis. We identified three distinct interaction regimes characterized by the relative strengths of the onsite and NN interactions. In Domain~I, for example, the chemical-potential extent of the half-filled CDW lobe changes from $\mu\in[0,2V]$ under PBC to $\mu\in[0,V]$ under bare OBC (in the atomic limit). Likewise, the upper phase boundary of the MI lobe with unit-filling changes from $U+2V$ to $U+V$. Similar boundary-induced shifts occur in Domain~II with $zV>U$, whereas in Domain~III, the boundaries of the OBC and PBC coincide in the atomic limit, but become progressively distinct at finite tunneling strengths. Notably, despite these substantial shifts in the chemical-potential phase boundaries, the critical tunneling strengths at the lobe tips remain nearly unchanged. This indicates that the boundary effects predominantly modify the particle-addition threshold, rather than the stability of the insulating phases against tunneling. 

We further establish the relevance of these boundary effects by examining the observables accessible in systems of one-dimensional dipolar lattice bosons. The bare OBC suppresses the structure factor in the CDW phase and narrows the hopping range over which the HI state is stabilized, as consistently reflected in the string-order and charge-gap measures. Importantly, the proposed DMEP correction substantially mitigates these boundary-induced phenomena by restoring the translational invariance (bulk-like density profile) and recovers the characteristic evolution of the structure factor, charge gap, and string order parameters. 

Although DMRG with bare-OBC captures the qualitative ground-state phase structure, it can yield significant deviations in the determination of quantum phase boundaries compared with the bulk PBC results. The proposed DMEP scheme addresses the boundary-induced effects while retaining the conventional open-chain structure of DMRG. At a fixed maximum bond dimension $\chi_{\max}=150$, DMEP exhibits sweep counts and truncation errors comparable to those obtained with bare OBC, whereas PBC requires more sweeps and generally yields larger truncation errors. Thus, DMEP combines the accuracy of PBC in reproducing the bulk phase properties with the favourable convergence characteristics of open-boundary DMRG. Beyond 1D systems, this approach may also provide a useful strategy for mitigating finite-boundary effects in higher-dimensional lattice tensor-network computations~\cite{orus2014practical}. The proposed scheme provides a practical route to examine bulk phase diagrams of finite-size systems and would be useful for comparison with experiments on dipolar quantum gases.

\begin{acknowledgments}
H.S. acknowledges support from AFOSR (FA9550-23-1-0034) and ARO (W911NF2210247). K.S. acknowledges support from the Science and Engineering Research Board, Department of Science and Technology, Government of India through Project No. SRG/2023/001569. 
\end{acknowledgments}

\bibliography{refs}
\appendix
\renewcommand{\thefigure}{A\arabic{figure}}
\setcounter{figure}{0}
\section{Phase boundary shift in atomic limit}
\label{app:appendB}
In the atomic limit, $J=0$, the stark difference between the phase boundaries under PBC and the bare OBC can be understood by comparing the lowest-energy particle-addition and particle-removal processes. Adding one boson to the $i$th lattice site with an initial occupation $n_i$ costs 
\begin{equation} 
  \Delta E_{+,i} = Un_i + V\sum_{j\in{\rm NN}(i)}n_j + h_i, \label{eq:atomic_local_addition} 
\end{equation} 
where $h_i=0$ for PBC and bare OBC. In the DMEP, the edge contributions are given by $h_1=Vn_0^\ast$ and $h_L=Vn_{L+1}^\ast$. This boundary correction is necessary for OBC because each edge site has only one physical nearest neighbor and can therefore support a lower-energy particle-addition process than a bulk site of the lattice.

\subsection{Half-filled CDW$(1,0)$ lobe} 

Consider the half-filled charge-density-wave configuration $\ket{\mathrm{CDW}(1,0)} = \ket{1,0,1,0,\ldots,1,0}$ for even $L$. Removing a boson from an occupied site leaves both the onsite and NN interaction energy unchanged, resulting in  
\begin{equation} 
  \mu^-_{\mathrm{PBC}} = \mu^-_{\mathrm{OBC}} = \mu^-_{\mathrm{dmep}} = 0. 
  \label{eq:atomic_cdw10_minus} 
\end{equation}

In PBC, adding a boson to an empty site costs energy $2V$, whereas adding it to an occupied site costs $U$. Thus, 
\begin{equation} 
  \mu^+_{\mathrm{PBC}} = \min(U,2V). 
  \label{eq:atomic_cdw10_pbc} 
\end{equation} 
Under bare OBC, an empty edge site has only one occupied neighbor, so 
\begin{equation} 
  \mu^+_{\mathrm{OBC}} = \min(U,V). 
  \label{eq:atomic_cdw10_obc} 
\end{equation} 
In Domain~I, where $2V<U$, these expressions reduce to 
\begin{equation} 
  \mu^+_{\mathrm{PBC}}=2V, \qquad \mu^+_{\mathrm{OBC}}=V. 
  \label{eq:atomic_domain1_cdw10} 
\end{equation} 
The half-filled lobe therefore extends over $\mu\in[0,2V]$ under PBC but is restricted to $\mu\in[0,V]$ under bare OBC. Consequently, the upper phase boundary corresponding to particle excitations 
lies lower under bare OBC than with PBC [see Fig.~\ref{fig:Phases_all_domain}(a)]. 

In Domain~II, where $V<U\leqslant2V$, the change in relative energetics makes doublon formation in the lowest particle-addition excitations under PBC, whereas bare OBC continues to favour particle addition at an empty edge site   
\begin{equation} 
  \mu^+_{\mathrm{PBC}}=U, \qquad \mu^+_{\mathrm{OBC}}=V. 
  \label{eq:atomic_domain2_cdw10}
\end{equation}
It is worth noting that the above energy hierarchy supports the density-wave phase over uniform MI phases.  

Within the DMEP correction, the density pattern extends beyond the physical edge, so that the corresponding auxiliary occupation is $n^\ast=1$. The resulting correction to the edge-addition energy is, therefore, given by
\begin{equation} 
  \Delta E_{+,{\rm edge}}^{\mathrm{dmep}} = V+V = 2V. 
  \label{eq:atomic_cdw10_dmep} 
\end{equation} 
Consequently, 
\begin{equation} 
  \mu^+_{\mathrm{dmep}} = \min(U,2V) = \mu^+_{\mathrm{PBC}}
\end{equation} 
in both Domains~I and II. In Domain~III with $V \geqslant U$, the onsite interaction strength becomes weaker than or comparable to the NN repulsion, reducing the sensitivity of the excitation energies to the occupation of neighbouring sites. Consequently, in the atomic limit, both boundary conditions yield identical critical values of $\mu$.         
\begin{figure*}
    \centering
    \includegraphics[width=\textwidth]{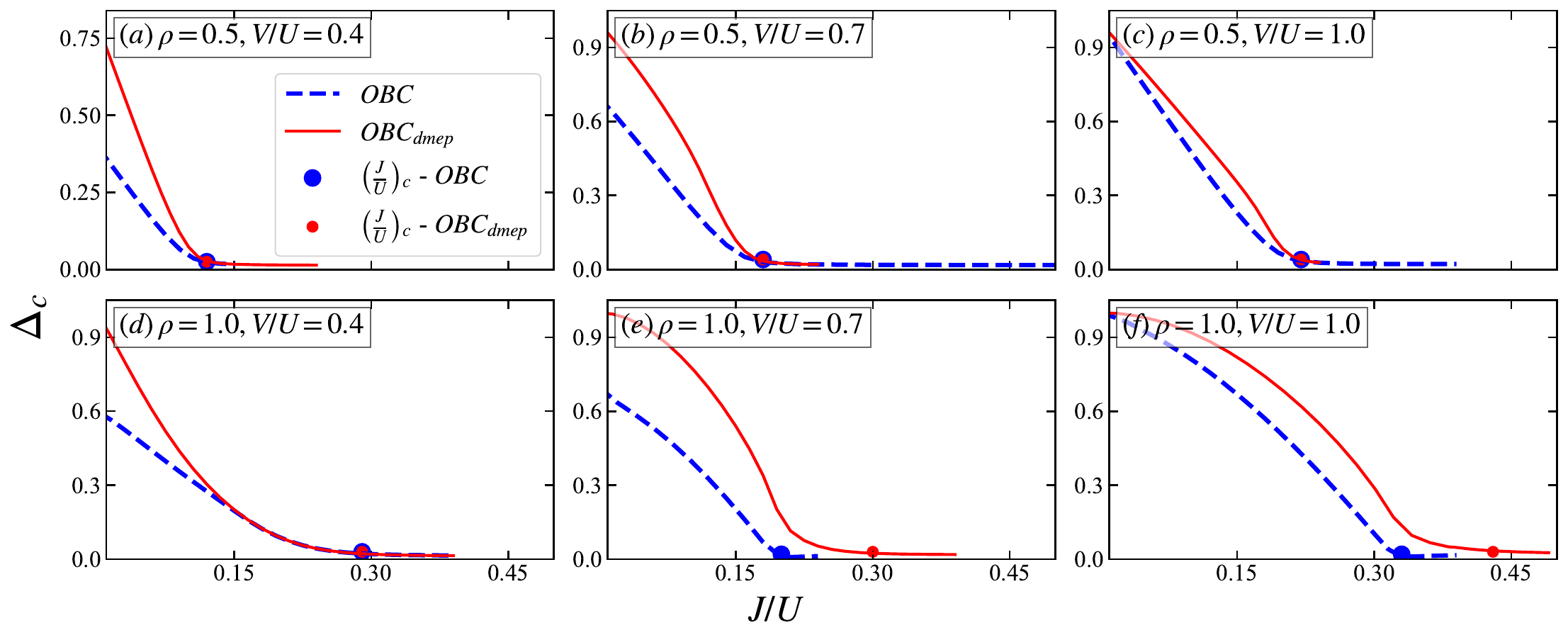}
    \caption{{
    Determination of the critical hopping strengths $(J/U)_c$ for the transitions from the gapped insulating phases to the gapless superfluid (or supersolid) phases in the three interaction domains. Panels (a)-(c) correspond to the lower insulating lobes at half-filling ($\rho=0.5$), while panels (d)-(f) correspond to the upper insulating lobes at unit-filling ($\rho=1.0$). The critical points are determined from the charge gap, which distinguishes the insulating and compressible regimes. Blue (dashed) and red lines represent the results obtained using bare OBC and OBC$_{\rm dmep}$, respectively. The corresponding critical points are indicated by blue and red filled circles.
    }}
  \label{fig:critical_points}
\end{figure*}
\subsection{Unit-filled MI$(1,1)$ lobe} 
For the unit-filled MI configuration, $\ket{\mathrm{MI}(1,1)} = \ket{1,1,\ldots,1}$, adding a boson to a bulk site costs an energy $U+2V$. Under bare OBC, however, the lowest-energy particle-addition process involves doublon formation at an edge, with an energy cost of only $U+V$. Hence, 
\begin{equation} 
  \mu^+_{\mathrm{PBC}}=U+2V, \qquad \mu^+_{\mathrm{OBC}}=U+V. \label{eq:atomic_mi_plus} 
\end{equation}
The lowest-energy hole excitation is generated by removing a boson from a bulk site, thereby removing two occupied NN bonds. Therefore, 
\begin{equation} 
  \mu^-_{\mathrm{PBC}} = \mu^-_{\mathrm{OBC}} = 2V. \label{eq:atomic_mi_minus} 
\end{equation}
For the MI embedding, the auxiliary occupations are $n_0^\ast = n_{L+1}^\ast = 1$. The DMEP thus restores the missing NN interaction contribution at each edge, yielding
\begin{equation}
  \mu^+_{\mathrm{dmep}} = U+2V, \qquad
  \mu^-_{\mathrm{dmep}} = 2V.
  \label{eq:atomic_mi_dmep}
\end{equation}

\subsection{Unit-filled CDW$(2,0)$ lobe} 
For sufficiently strong NN repulsion, the unit-filled ground state in the atomic limit is the charge-density-wave configuration, $\ket{\mathrm{CDW}(2,0)} = \ket{2,0,2,0,\ldots,2,0}$. Removing one boson from a doubly occupied site reduces the onsite interaction energy by $U$, yielding
\begin{equation}
  \mu^-_{\mathrm{PBC}} = \mu^-_{\mathrm{OBC}} = \mu^-_{\mathrm{dmep}} = U. 
  \label{eq:atomic_cdw20_minus} 
\end{equation}
Under PBC, adding a boson to a doubly occupied site changes its occupation from two to three, incurring an energy cost of $2U$. In contrast, adding bosons to an empty site costs $4V$. Therefore, 
\begin{equation}
  \mu^+_{\mathrm{PBC}} = \min(2U,4V).
  \label{eq:atomic_cdw20_plus}
\end{equation}
Under bare OBC, particle-addition at an empty edge site costs only $2V$. Consequently, 
\begin{equation}
  \mu^+_{\mathrm{OBC}} = \min(2U,2V).
  \label{eq:atomic_cdw20_obc}
\end{equation}
In Domain~II, where $V<U\leqslant2V$, the energy hierarchy yields  
\begin{equation} 
  \mu^+_{\mathrm{PBC}}=2U, \qquad \mu^+_{\mathrm{OBC}}=2V. \label{eq:atomic_domain2_cdw20} 
\end{equation}
In Domain-III, the bare OBC particle-addition process at an empty edge site costs $2V$, with $2V \geqslant 2U$. The lowest-energy particle-addition process involves changing the occupation of a double-occupied site from two to three, as in the PBC case. Thus,
\begin{equation}
    \mu^+_{\mathrm{OBC}} = \mu^+_{\mathrm{PBC}} = \mu^+_{\mathrm{dmep}} = 2U.
    \label{eq:atomic_dom3_cdw20}
\end{equation}
This explains the absence of a boundary-induced shift in the phase boundaries of Domain-III in the atomic limit. The corresponding atomic-limit thresholds for the three interaction regimes are summarized in a table shown below. 
\begin{equation*}
  \begin{array}{|c|c|c|c|} \hline
  \text{State and regime} & \mu_{\mathrm{PBC}}^+ & \mu_{\mathrm{OBC}}^+ & \mu_{\mathrm{dmep}}^+ \\ \hline
  \mathrm{CDW}(1,0),\;2V<U & 2V & V & 2V  \\ \hline
  \mathrm{CDW}(1,0),\;V<U\leqslant2U & U & V & U \\ \hline
  \mathrm{MI}(1,1) & U+2V & U+V & U+2V \\ \hline
  \mathrm{CDW}(2,0),\;V<U\leqslant2V & 2U & 2V & 2U \\ \hline
  \mathrm{CDW}(2,0),\;V\geqslant U & 2U & 2U & 2U \\\hline
  \end{array}.
  \label{table:atomic_limits}
\end{equation*}

\section{Determination of critical hopping strengths of CDW-(SS) SF transitions}
\label{app:appendC}
Fig.~\ref{fig:critical_points} presents the numerical determination of the critical hopping strengths $(J/U)_{c}$ that separate the incompressible insulating phases from the compressible phases, namely, supersolid and superfluid phases, for three different NN interaction strengths. The critical hopping strengths in the phase diagrams [Fig.~\ref{fig:Phases_all_domain}] are extracted from the behaviour of the charge gap $\Delta_{c}$ [Eq.~\ref{eq:charge_gap}]. The charge gap remains finite in the incompressible phases, whereas its vanishing $\Delta_c \approx 0$, at a given chemical potential signals the transitions to a compressible phase. This criterion has been widely employed in previous theoretical studies~\cite{kuhner_1998,Ejima_2011} to  locate quantum critical points. We used $\Delta_c$ to determine the phase boundaries of the insulating lobes across all three interaction domains discussed in the main text, including the CDW--HI and insulating--(SS) SF transitions. 

The DMEP correction modifies the critical hopping strengths associated with the transitions to compressible phases under OBC. This is particularly evident in the unit filling for $V=0.4$ and $V=0.7$, as shown in Fig.~\ref{fig:critical_points}(e) and Fig.~\ref{fig:critical_points}(f), respectively. At half-filling, the supersolid phase is absent, and the critical hopping strengths obtained with bare OBC and OBC with DMEP correction consequently coincide. In contrast, at unit filling, the existence of a finite supersolid regime for sufficiently strong NN repulsion $V$ leads to different critical hopping strengths for bare OBC and OBC with DMEP correction. The correction restores the critical hopping strengths at different values of $V$, consistent with the corresponding PBC results. This behaviour also agrees with the ground-state phase diagrams obtained in the grand canonical ensembles, as presented in Fig.~\ref{fig:Phases_all_domain}.  

\section{Distribution of particle number and identification of insulating phases}
\label{app:number_scan} 
The particle-number distribution in the $J$-$\mu$ plane provides a direct microscopic interpretation of the boundary-induced shift in the phase boundaries under OBC. 
\begin{figure}[H] 
  \centering 
  \includegraphics[width=\columnwidth]{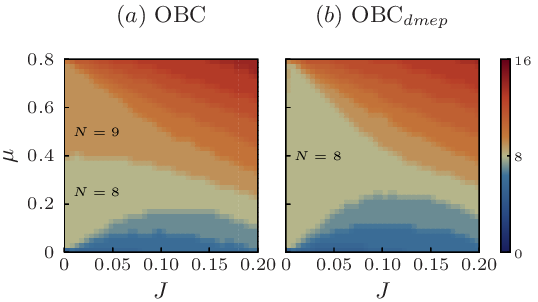} 
  \caption{Distribution of the total particle number $N$ in the ground state as a function of $J$ and $\mu$. Panels (a) and (b) show the results obtained using bare OBC and $\mathrm{OBC}_{\mathrm{dmep}}$, respectively, for a chain of length $L=16$. Under bare OBC, the nominally half-filled insulating region comprises the particle-number sectors $N=8$ and $N=9$. In contrast, the $N=9$ sector is absent under $\mathrm{OBC}_{\mathrm{dmep}}$, which preserves the commensurate particle number $N=L/2=8$ throughout the corresponding insulating region.}
  \label{fig:number_scan} 
\end{figure} 
Fig.~\ref{fig:number_scan} shows the distribution of particle-number in the ground state as a function of $J$ for the first lobe. For a system size $L=16$, the commensurate half-filled state corresponds to $N=L/2=8$ particles within the insulating CDW phase. However, in bare OBC, the insulating region is divided into two sectors with particles $N=8$ and $N=9$ [Fig.~\ref{fig:number_scan}(a)]. In contrast, incorporating the DMEP correction restores the half-filled occupation throughout the insulating region, thereby recovering the correct phase boundary [Fig.~\ref{fig:number_scan}(b)]. 

Note that the emergence of the $N=9$ sector can be attributed to the reduced particle-addition energy at the open-chain boundary. In the atomic limit, adding a particle to an empty edge site of the half-filled CDW$(1,0)$ configuration costs $\mu_{\mathrm{edge}}^{+}=V$, whereas the corresponding particle-addition energy in the bulk under PBC is $\mu_{\mathrm{bulk}}^{+}=2V$. Consequently, for $V<\mu<2V$, the ground state of bare-OBC accommodates one additional particle, while the corresponding ground state of PBC remains in the commensurate $N=L/2$ sector. Thus, the additional particle represents a boundary-localized excitation arising from the missing NN interaction bond, rather than a distinct bulk insulating phase. 

For $\mathrm{OBC}_{\mathrm{dmep}}$, the edge correction restores the missing static interaction field. Adding a particle to an empty edge site then costs 
\begin{equation} 
  \mu_{\mathrm{edge,dmep}}^{+} = V+V = 2V, 
\end{equation} 
which coincides with the bulk particle-addition threshold. The anomalous $N=L/2+1$ sector is therefore eliminated, and the commensurate particle-number plateau is restored, in agreement with the corresponding PBC result. Although the additional particle changes the average density only by 
\begin{equation} 
\frac{N+1}{L}-\frac{N}{L} = \frac{1}{L}, 
\end{equation} 
this does not imply that the corresponding chemical-potential interval vanishes in the thermodynamic limit, $L\rightarrow\infty$. The density contribution of a single boundary particle is subextensive, and its binding energy remains finite. In the atomic limit, the difference between the bulk and edge particle-addition threshold is given by 
\begin{equation} 
  \mu_{\mathrm{bulk}}^{+} - \mu_{\mathrm{edge}}^{+} = V,
\end{equation} 
which is independent of the system size $L$. Thus, although the $N=L/2$ and $N=L/2+1$ sectors become indistinguishable in the thermodynamic limit at the particle density level, the boundary-induced shift in the particle-addition threshold can remain finite. 

Although the above particle-number distribution in Fig.~\ref{fig:number_scan} is shown for a relatively small system with $L=16$ sites, we have verified that the same boundary-particle mechanism persists for larger system sizes. Specifically, bare OBC allows an additional particle to occupy the reduced-coordination edge site, whereas the DMEP correction removes this energetic advantage and restores the
commensurate particle-number sector.
\end{document}